\documentclass[10pt, a4paper, twocolumn]{article}

\usepackage[utf8]{inputenc}
\usepackage{amsmath, amssymb}   
\usepackage{graphicx}           
\graphicspath{{figures/}}        
\usepackage{caption}
\usepackage[table]{xcolor}
\usepackage{tabularx}
\usepackage{booktabs}           
\usepackage{float}              
\usepackage{placeins}           
\usepackage[margin=0.75in]{geometry}
\usepackage[super,sort&compress]{natbib}    
\usepackage[hidelinks]{hyperref}

\usepackage{needspace}
\usepackage{authblk}

\newcommand{\sref}[1]{\textsuperscript{\scriptsize [#1]}}  

\title{Competition between superconductivity and ferromagnetism in two-dimensional electron gases at (111) KTaO\textsubscript{3}/LaTiO\textsubscript{3} interfaces}

\author[ ]{%
  Mostafa I. S. Marzouk\textsuperscript{1,2,*},
  Anupam K. Singh\textsuperscript{1}, Igor Maznichenko\textsuperscript{1,3},
  Malleswararao Tangi\textsuperscript{1,4},\\
  Sergey Ostanin\textsuperscript{3}, Ilya Kostanovski\textsuperscript{1}, Pierre-Jean Zermatten\textsuperscript{1}, Arthur Ernst\textsuperscript{1,5},\\
  Samir Lounis\textsuperscript{3,6}, Banabir Pal\textsuperscript{1}, and Stuart S. P. Parkin \textsuperscript{1}}
\date{\today}

\affil[1]{Max-Planck Institute of Microstructure Physics, Weinberg 2, 06120 Halle, Germany.}
\affil[2]{Department of Physics, Faculty of Science, Capital University, 11795 Cairo, Egypt.}
\affil[3]{Institute of Physics, Martin Luther University Halle-Wittenberg, 06120 Halle, Germany.}
\affil[4]{Indian Institute of Technology Guwahati, 781039 Guwahati, India.}
\affil[5]{Institute for Theoretical Physics, Johannes Kepler University, Altenberger Stra\ss e 69, 4040 Linz, Austria.}
\affil[6]{Halle-Berlin-Regensburg Cluster of Excellence ``Center for Chiral Electronics'', Germany.}
\affil[*]{Email of the author: mostafamarzouk909@gmail.com}

\begin{document}

\twocolumn[
  \begin{@twocolumnfalse}
    \maketitle
    \begin{abstract}
      The coexistence of ferromagnetism and superconductivity is rare due to the conflict between the anti-parallel spin arrangement within a Cooper pair and the parallel spin alignment in typical ferromagnets. Here we show that both superconductivity and ferromagnetism exist within high mobility, two-dimensional electron gases (2DEGs) formed at the interface between (111) oriented surfaces of single crystals of the nonmagnetic band insulator KTaO\textsubscript{3} (KTO) and thin overlayers of the antiferromagnetic Mott insulator LaTiO\textsubscript{3} (LTO). Clear signatures of ferromagnetic order are evidenced by square hysteresis loops in the anomalous Hall resistance and out-of-plane magnetization, with closely matching coercive fields. Notably, we could distinguish oxygen vacancy induced bulk magnetism in the KTO substrate from magnetism of the 2DEGs that likely arises from TiO\textsubscript{6} octahedral tilting in the KTO/LTO interface. Additionally, we observe superconductivity with a transition temperature that varies non-monotonically with the LTO layer thickness. Remarkably, the resulting thickness-dependent phase diagram, capturing the competition and coexistence of ferromagnetism and superconductivity, exhibits a resemblance to the doping-dependent phase diagrams of unconventional superconductors.
    \end{abstract}
    \vspace{1.2em}
  \end{@twocolumnfalse}
]

\section{Introduction}
Over the past two decades, extensive research has focused on two-dimensional electron gases (2DEGs) that are formed at the interfaces between SrTiO\textsubscript{3} (STO) and various insulating oxides, such as LaAlO\textsubscript{3} (LAO)\cite{RN1,RN2} and GdTiO\textsubscript{3}\cite{RN3}. These interfacial 2DEGs exhibit various exotic properties, including ferromagnetism\cite{RN4,RN5,RN6,RN7,RN8,RN9}, superconductivity with transition temperatures ($T_{SC}$) reaching up to ~250 mK\cite{RN10,RN11,RN12,RN13}, and most notably, the coexistence of superconductivity and ferromagnetism\cite{RN14,RN15,RN16}. However, ferromagnetic 2DEGs in STO/LAO heterostructures typically suffer from low electron mobility\cite{RN5}, and the superconductivity is strongly suppressed when ferromagnetic order is present\cite{RN14}.
In this context, 2DEGs at the KTaO\textsubscript{3} (KTO) interface offer an alternate platform. In particular, 2DEGs at the KTO (100) interface\cite{RN17,RN18,RN19} combine high carrier mobility with robust ferromagnetism\cite{RN20,RN21}, while superconductivity with $T_{SC}$ as high as 2.2 K has been reported in 2DEGs arising at the KTO(110) and (111) interfaces\cite{RN22,RN23,RN24,RN25,RN26}. These observations suggested that the electronic ground states in KTO-based 2DEGs were strongly crystallographic-direction dependent, initially pointing toward a dichotomy in which (100)-oriented interfaces predominantly supported ferromagnetism while (110) and (111) interfaces hosted superconductivity in the apparent absence of magnetism \cite{RN23,RN24,RN26}. However, subsequent advances have revealed a significantly richer phase diagram that transcends this strict orientation boundary. Notably very recently, superconductivity has been realized at  KTO(001)/CaZrO\textsubscript{3} interfaces, although with a much lower $T_{SC}$ of ~ 0.25 K \cite{RN27}. Only recently, has the coexistence of superconductivity and magnetism been reported in amorphous (111)-oriented KTO heterostructures such as KTO/LAO , and KTO/YAlO\textsubscript{3} (YAO)\cite{RN28} and in amorphous (111)- oriented KTO/ CaZrO\textsubscript{3} heterointerfaces\cite{RN29}. However, in these heterostructures magnetism arises from oxygen-deficiency-induced bulk moments in KTO, rather than the interfacial 2DEG itself, implying that the two orders are essentially decoupled. There are also some indications of magnetism from magneto-transport measurements in KTO/EuO based heterostructures\cite{RN20}, but, given that EuO itself is ferromagnetic, it remains unclear if the 2DEGs themselves are ferromagnetic. Thus, a central open question remains: can superconductivity and magnetism be stabilized intrinsically within KTO-based interfacial 2DEGs?
Here we investigate the electronic structure of the interface between KTO and the antiferromagnet Mott- Hubbard LaTiO\textsubscript{3} (LTO) which hosts a Ti 3d\textsuperscript{1} ($t_{2g}$) electronic configuration. We show that the 2DEGs formed at the (111)-oriented KTO/LTO interface exhibit both superconductivity and ferromagnetism that originate within the interfacial electron gas itself. Both the anomalous Hall resistance and magnetization versus out-of-plane magnetic field show clear square hysteresis loops with closely matching coercive fields at low temperatures. Notably, by combining temperature-dependent magnetic and transport measurements, we disentangle oxygen-vacancy-induced bulk magnetism within the KTO substrate from the interfacial response, establishing that ferromagnetism emerges intrinsically within the 2DEGs. Additionally, we observe superconductivity with a transition temperature ($T_{SC}$) that varies non-monotonically with the LTO layer thickness. The resulting thickness-dependent phase diagram, capturing the competition and coexistence of ferromagnetism and superconductivity, exhibits a resemblance to the doping-dependent phase diagrams of unconventional superconductors. Furthermore, we show that the superconductivity at this KTO (111)/LTO heterointerface is proven to be anisotropic. Our ab initio simulations show a finite ferromagnetic component perpendicular to and localized at the interface, driven by $TiO_{6}$ octahedral tilting. This structural distortion likely dictates the thickness-dependent evolution of both magnetism and superconductivity in these heterostructures. Because both superconductivity and ferromagnetism originate at the interface, the two order parameters are intrinsically coupled and compete with one another, establishing this interface as a particularly rich and tunable platform for exploring interfacial quantum phases.

\section{Results and Discussion}
A schematic of the KTO/LTO (111) heterostructure is shown in Fig. 1a. Bulk KTO is a cubic, non-magnetic band insulator\cite{RN30,RN31} with large spin-orbit coupling (SOC), whereas bulk LTO is a Mott insulator that develops G-type antiferromagnetic order below the Neel temperature, $T_{N}$ ~140 K\cite{RN32,RN33,RN34,RN35,RN36}. We grow epitaxial LTO layers on (111) oriented KTO substrates using a molecular beam epitaxy technique (see methods for details). Previous studies have shown that thin LTO layers grown on KTO adopt a pseudo-cubic structure\cite{RN24}. Consistent with this, we find that the LTO layers grown on KTO (111) exhibit lattice constants very close to that of the KTO substrate\cite{RN31}. High resolution X-ray diffraction $\theta$--$2\theta$ scans, together with reflection high energy electron diffraction (RHEED), confirm that the LTO layers grow epitaxially over a wide thickness range (see Fig. 1b).
\begin{figure*}[t]
    \centering
    \includegraphics[width=\textwidth]{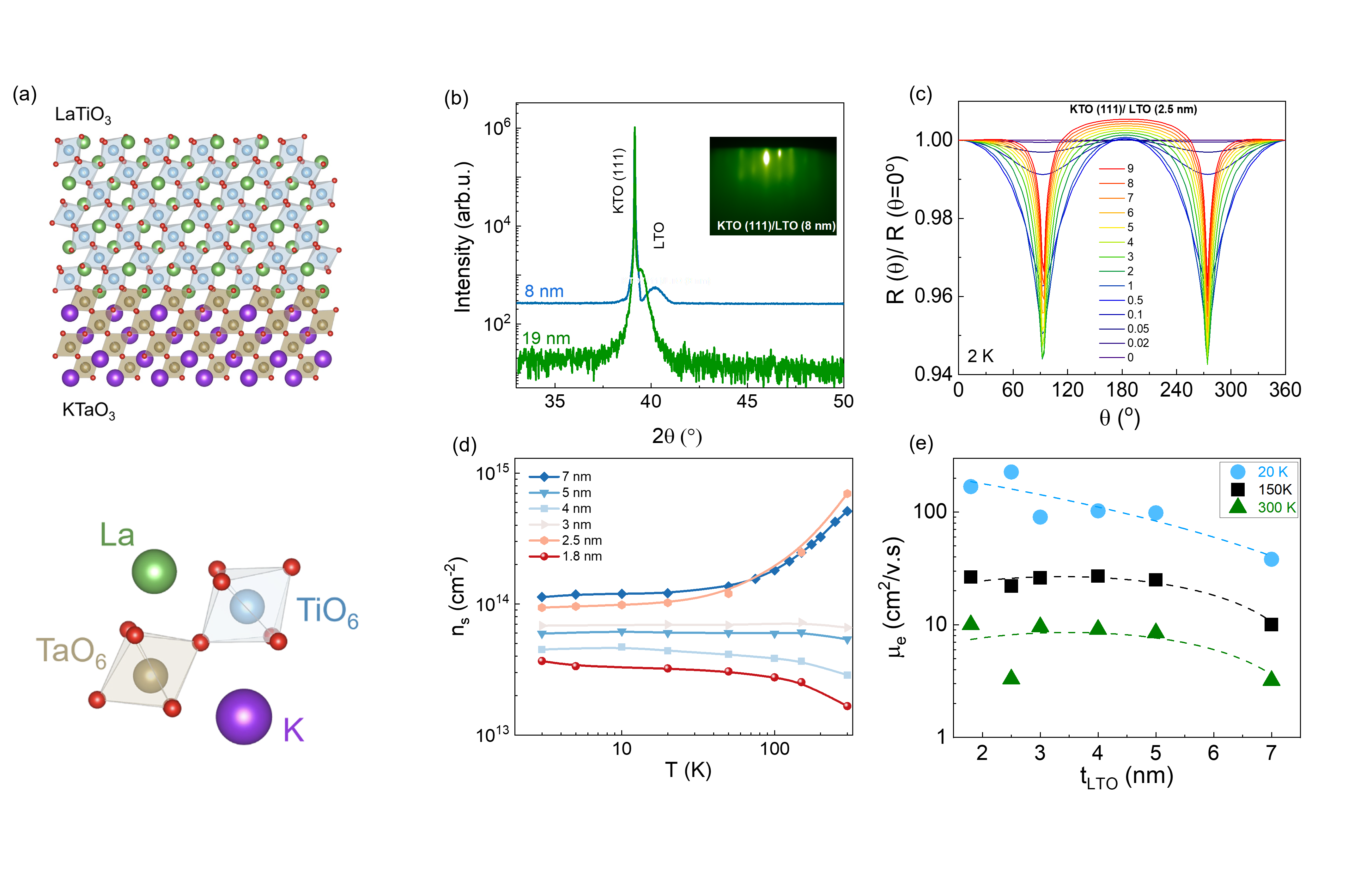}
    \caption{Crystal structure and two-dimensional transport at $\mathrm{KTaO}_3/\mathrm{LaTiO}_3$ interfaces. (a)~Schematic of the crystal structure of the KTO/LTO heterostructure along $[111]$. The bottom panel shows a schematic of the connection between a $\mathrm{TiO}_6$ and a $\mathrm{TaO}_6$ octahedron at the interface. (b)~$\theta$--$2\theta$ X-ray diffraction patterns of LTO films with $t_{\text{LTO}} \sim 8\text{ nm}$ and $19\text{ nm}$ grown on $(111)$ KTO. The inset shows a reflection high-energy electron diffraction (RHEED) pattern for $t_{\text{LTO}} \sim 8\text{ nm}$. (c)~Variation of the longitudinal resistance normalized to its value at $\theta = 0^{\circ}$, measured at $2\text{ K}$ as a function of the orientation of a constant magnetic field rotated in a plane perpendicular to the KTO/LTO interface. Data for several magnetic fields of different strengths up to $9\text{ T}$ (as indicated by the different colors) are shown. (d)~Sheet carrier density and (e)~electron mobility as a function of the thickness of the LTO layer at several temperatures.}
    \label{fig:fig1}
\end{figure*}
The temperature dependence of the sheet resistance ($R_{s}$) of KTO/LTO heterostructures exhibit clear metallic behavior (Fig.~S1d in the SI). The angular dependence of longitudinal electrical resistance normalized to resistance value at $\theta = 0^{\circ}$ in an external magnetic field, rotated by $360^{\circ}$ in a plane oriented perpendicular to the interface direction, reveals a characteristic two-fold symmetry, consistent with 2D interfacial transport (Fig.~1c). We have also carried out Hall measurements over a wide temperature range and for varying LTO thicknesses (Fig.~S1d). The sheet carrier density ($n_{s}$) and the carrier mobility ($\mu_{\mathrm{s}}$) of the 2DEGs were extracted from these Hall data at high positive magnetic fields using a single carrier model. The temperature and thickness dependent variations of $n_{s}$ and $\mu_{\mathrm{s}}$ are shown in Fig.~1(d, e). We find that the electron mobility at $2\text{ K}$ is as high as 240 $\mathrm{cm^2/(V\cdot s)}$, consistent with those reported for (100)KTO/LTO heterostructures\cite{RN19}. In addition, we also observe that the longitudinal magnetoresistance as a function of the in-plane magnetic field ($R_{xx}$ vs H) displays a butterfly-shaped hysteresis (Fig.~2a), which is indicative of magnetic ordering within the 2DEG.
Anomalies were observed in the Hall data at low fields. To study these, a linear background subtraction, followed by anti-symmetrization, was employed to remove the ordinary Hall contribution, following the procedure outlined in\cite{RN37} (see SM, Fig.~S2 for details). The resulting anomalous Hall resistivity ($\rho_{\mathrm{AHE}}$) exhibits a pronounced square hysteresis loop with a coercivity of $\sim 0.02\text{ T}$, as shown in Fig.~2b for a representative $2.2\text{ nm}$ thick (111)KTO/LTO heterostructure. The temperature dependence of $\rho_{\mathrm{AHE}}$ (Fig.~2b) indicates a magnetic transition at $\sim 20\text{ K}$. Furthermore, we find that the magnitude of $\rho_{\mathrm{AHE}}$ is largest for the thinnest LTO layer thicknesses ($t_{LTO}$) and decreases rapidly with increasing ($t_{LTO}$) (See SM Fig.~S3). These observations provide clear evidence for magnetic ordering of the 2DEG at (111)-oriented KTO/LTO interfaces, in the ultrathin LTO limit.
\begin{figure*}[t]
    \centering
    \includegraphics[width=\textwidth]{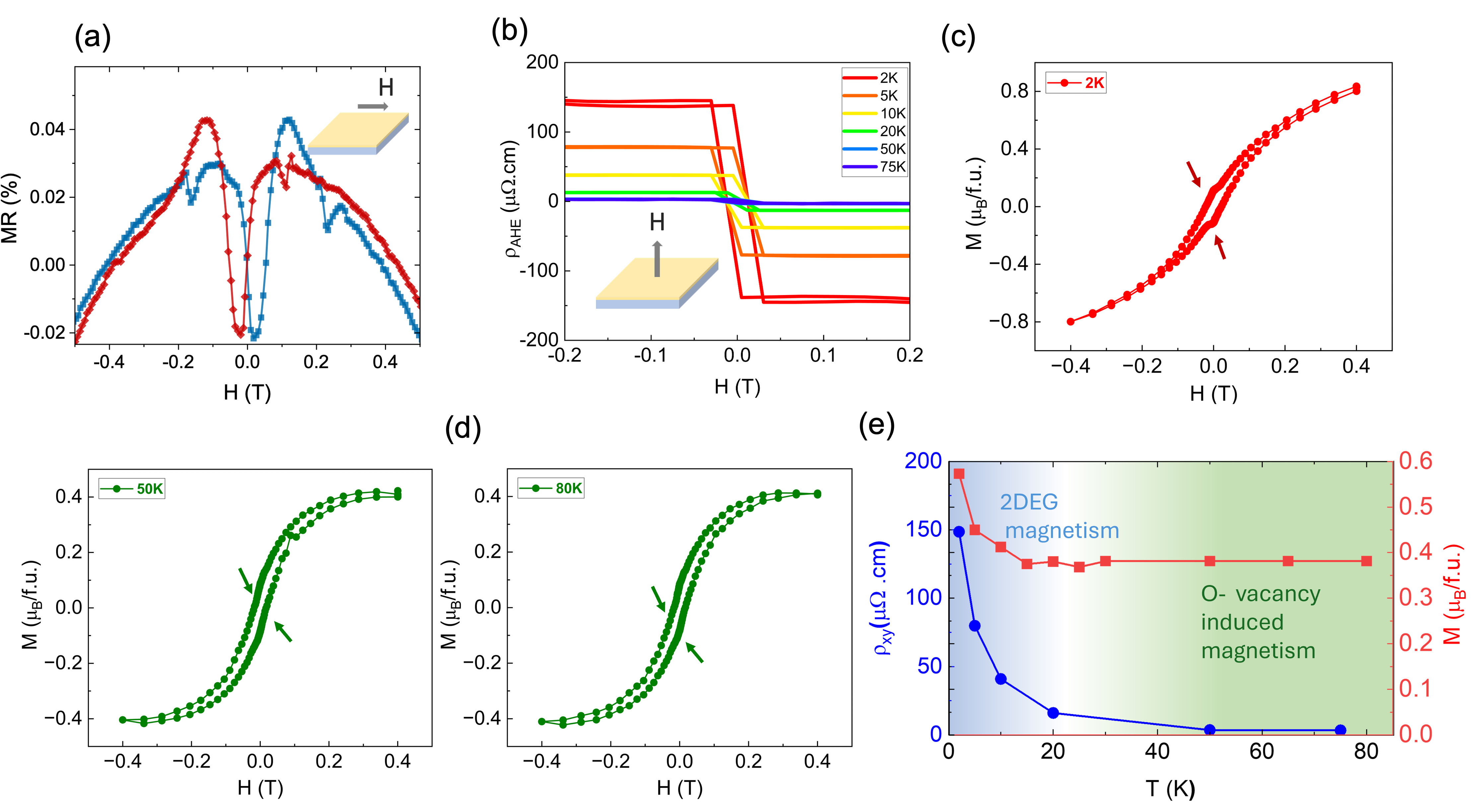}
    \caption{Ferromagnetism of the 2DEG. (a)~Dependence of the magnetoresistance on the in-plane magnetic field showing hysteretic behavior, which suggests a magnetic response from the 2DEG. (b)~Temperature-dependent variation of the anomalous Hall resistivity ($\rho_{\text{AHE}}$) versus out-of-plane magnetic field curves, showing evidence of low-temperature ferromagnetism arising from the interfacial 2DEG for a representative $2.2\text{ nm}$ thick LTO layer. (c)~Magnetization measurements as a function of out-of-plane magnetic field for a representative $2.5\text{ nm}$ thick LTO layer show two magnetic contributions. A square-shaped loop at small magnetic fields is indicated by the red arrows. (d)~Magnetization versus out-of-plane magnetic field hysteresis loops at higher temperatures ($50\text{ K}$ and $80\text{ K}$) show that the small square-shaped contribution disappears at higher temperatures. Note that the diamagnetic contribution at high fields was subtracted using the slope of the data measured at $80\text{ K}$ in (c)--(e). (e)~Saturation Hall resistivity (sample with $t_{\text{LTO}} = 2.2\text{ nm}$) and out-of-plane magnetization (sample with $t_{\text{LTO}} = 2.5\text{ nm}$) versus temperature, showing evidence for two magnetic contributions. Note that the magnetic moment values for all temperatures were extracted from the hysteresis loops at $H = 0.2\text{ T}$ (see Fig.~S4).}
    \label{fig:fig2}
\end{figure*}
Independent confirmation of the magnetic behavior was obtained through SQUID magnetometry measurements as a function of $t_{LTO}$. Exemplary out-of-plane magnetic hysteresis loops on the KTO/LTO ($2.5\text{ nm}$) heterostructure at $2\text{ K}$, $50\text{ K}$, and $80\text{ K}$ are shown in Fig.~2c, d, respectively. A linear background was subtracted from the experimental data to account for the diamagnetic contribution from the substrate, by using the slope of the $80\text{ K}$ data as a fixed subtraction constant for all temperatures (see Fig.~S4 for details). The resulting magnetic hysteresis loops at $2\text{ K}$ show two distinct magnetic contributions (Fig.~2c). Interestingly, a sharp kink is observed in the M(H) loop, which corresponds to a square-shaped hysteresis with a coercive field of approximately $0.02\text{ T}$, very similar to that extracted from the anomalous Hall measurements. We attribute this low-coercivity component to ferromagnetic ordering of the interfacial 2DEG. Consistent with the AHE results, this feature is fragile and disappears above $20\text{ K}$. In addition, we also observe a second magnetic contribution, characterized by a much larger hysteresis that persists with a minimal temperature dependence up to at least $80\text{ K}$, the maximum temperature at which we carried out measurements (see Fig.~2d, e). The absence of a corresponding AHE signature associated with this component suggests that it originates from the insulating part of the LTO layer or the KTO substrate\cite{RN38}. To distinguish between these possibilities, we performed X-ray magnetic circular dichroism (XMCD) measurements at the Ti L3,2 edges, as shown in Fig.~S5 (see the Methods section for experimental details). The XMCD signal reveals only a very small magnetic moment associated with Ti ions (see Fig.~S5), indicating that the dominant high-temperature magnetic contribution does not originate from the insulating LTO layer. Instead, these results strongly suggest that the larger magnetic signal arises from the KTO substrate itself, likely associated with oxygen-vacancy-induced magnetism, consistent with previous reports on KTO-based interfaces\cite{RN28}. We note that earlier studies have typically reported a single magnetic contribution in KTO-based heterostructures that is attributed to oxygen vacancies. In contrast, our measurements clearly resolve two distinct magnetic components. The close correspondence between the coercive fields of the low-temperature magnetic hysteresis loops and the anomalous Hall effect provides clear evidence that the interfacial 2DEG itself undergoes magnetic ordering. The evolution of these magnetic phases as a function of temperature and LTO thickness is summarized in the phase diagram shown in Fig.~2e and Fig.~S3, highlighting the emergence of interfacial ferromagnetism uniquely stabilized in the (111)-oriented KTO/LTO heterostructures. Fig.~S5c displays the magnetic moment as a function of the applied magnetic field of a representative KTO(111)/LTO ($2.5\text{ nm}$) sample, measured in the normal state at $2\text{ K}$ for both in-plane and out-of-plane field orientations. The distinct hysteresis loops reveal pronounced magnetic easy-axis anisotropy favoring the in-plane direction, consistent with the observed interfacial ferromagnetic ordering of the system.
Previously, experimental reports have shown that oxygen vacancies in KTO can induce magnetism evidenced by an anomalous Hall effect\cite{RN28,RN37}. Consistent with these reports, our ab-initio DFT calculations indicate that oxygen vacancies in KTO can give rise to magnetic moments as large as $\approx$ 0.06 $\mu_{\mathrm{B}}$ per oxygen vacancy (see Fig.~S6b). We further investigate the microscopic origin of the low-temperature ferromagnetism associated with the interfacial 2DEG using DFT calculations (see the methods section for details). In bulk LTO, the $TiO_{6}$ octahedra are tilted by an angle $\theta_{\mathrm{tilt}}$ $\approx$$26^\circ$. Prior theoretical work has shown that a reduction of this tilt angle below $\theta_{\mathrm{tilt}}$ $\approx$$20^\circ$, drives an insulator-to-metal transition in LTO layers\cite{RN38}. Motivated by this possibility, we calculated the evolution of $\theta_{\mathrm{tilt}}$ in an 8-formula unit thick LTO layer on KTO (111) (Fig. 3a). Our DFT results reveal that $\theta_{\mathrm{tilt}}$ at the interface and surface of the LTO layer are significantly lower than in the interior, and that these layers are metallic. On the other hand, the tilting angle in the interior of the LTO layer is constant at $\approx$$24^\circ$ indicating that the interior is likely insulating in nature.
\begin{figure*}[!t]
    \centering
    \includegraphics[width=0.95\textwidth, height=0.40\textheight, keepaspectratio]{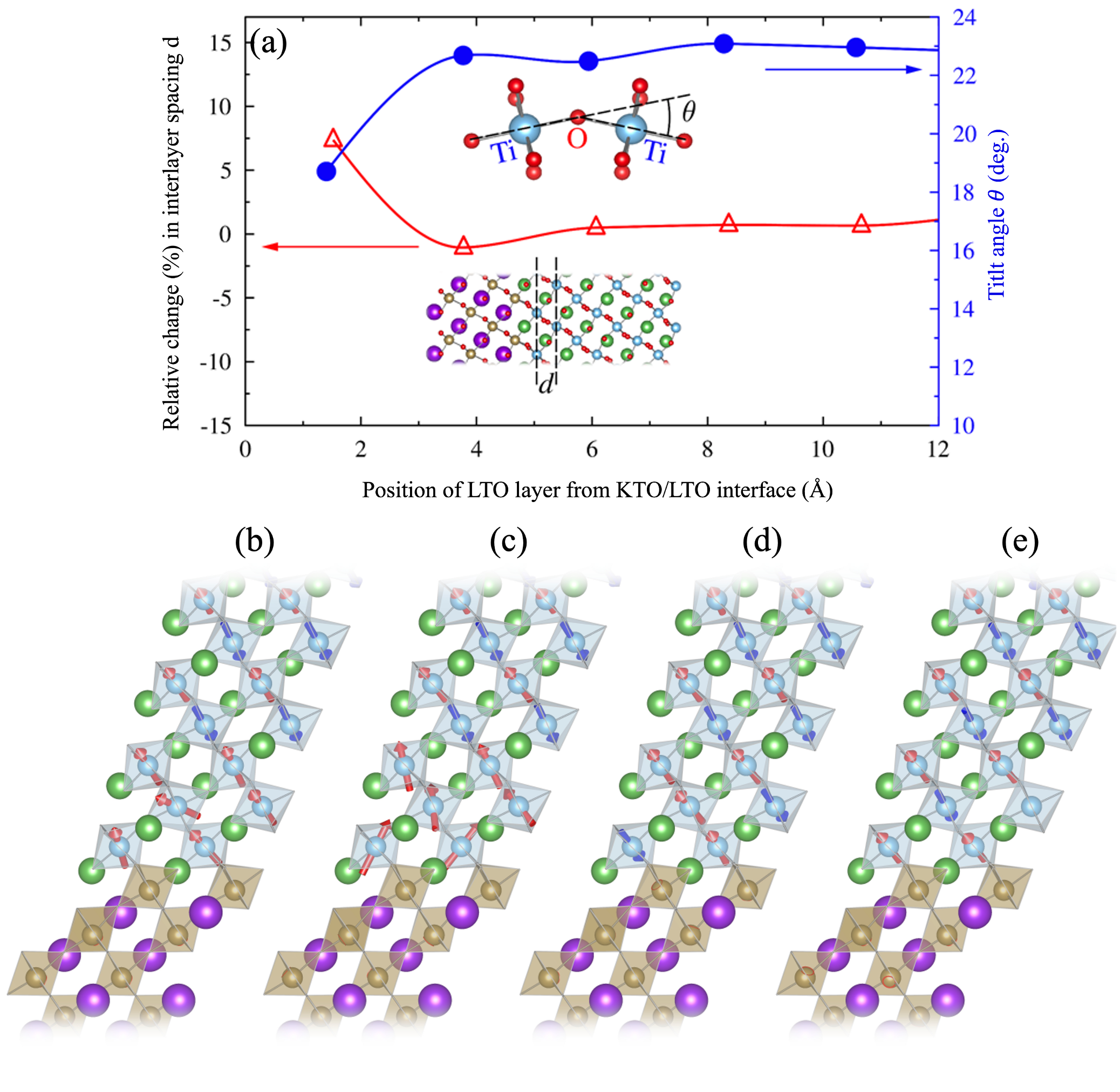}
    \caption{(a)~Relative LTO interlayer distance and tilt angle of the $\mathrm{TiO}_6$ octahedra versus LTO layer position away from the $\mathrm{KTO}/\mathrm{LTO}\ (111)$ interface. (b)--(e)~Hierarchy of magnetic configurations, computed for the $8\text{-u.c.}$-thick LTO on $\mathrm{KTO}(111)$ and seen within the first three Ti layers: (b)~energetically preferable ferromagnetic alignment, (c)~noncollinear alignment with a positive component along the $[111]$ direction, (d)~intralayer (A-type) antiferromagnetic alignment, and (e)~bulk-like G-type antiferromagnetic alignment along $[111]$. The hierarchy energetics and magnetic moment values calculated for each configuration are shown in Table~S1.}
    \label{fig:fig3}
\end{figure*}
In Fig.~3b, the layer-resolved magnetic moments at the KTO/LTO interface are shown for the ground state. At such an interface, the interplay of spin-orbit coupling, broken inversion symmetry and tilting of the $TiO_{6}$ octahedra can give rise to a rich magnetic behavior. We find the Ti moments are predominantly ferromagnetically aligned at the interface, with a slight spin–orbit-induced canting away from the $TiO_{6}$ octahedral diagonal and evolve into an antiferromagnetic order away from the interface. This configuration exhibits a finite interfacial ferromagnetic magnetization, with both out-of-plane and in-plane components, localized within the first three Ti layers. It represents the lowest-energy magnetic state identified in our calculations. In addition, we find three metastable magnetic configurations (Fig.~3c--e), with energies few meV per formula unit higher than that of the interfacial ferromagnetic state (see Table~S1 in the Supplemental Material). Fig.~3c, for instance, shows a spin spiral localized near the interface, which gradually evolves into antiferromagnetic order away from the interface. This configuration lies $7\text{ meV/f.u.}$ above the interfacial ferromagnetic state. The spiral, driven by the Dzyaloshinskii--Moriya interaction~\cite{RN39,RN40}, also gives rise to a ferromagnetic-like component along the $[111]$ direction. The relative energies of these magnetic configurations are strongly influenced by the interfacial undertilting, which progressively recovers as the LTO film thickness increases. The next-lowest-energy configuration is the intralayer antiferromagnetic (A-type AFM) state shown in Fig.~3d, lying $18\text{ meV/f.u.}$ above the interfacial ferromagnetic state. This is followed by the G-type AFM configuration shown in Fig.~3e, which lies $25\text{ meV/f.u.}$ higher in energy and corresponds to the bulk LTO ground state.

Overall, the two lowest-energy configurations identified here as the interfacial ferromagnetic state and the spin spiral both exhibit a finite ferromagnetic component localized at the interface and oriented perpendicular to it. This interfacial magnetization emerges from interface-induced modifications of the reduced $\mathrm{TiO}_6$ octahedral tilting and may account for the experimentally observed interfacial ferromagnetism in thin LTO films.

Investigating the atom-resolved local density of states at the interface (Fig.~S7) we identify the 2DEG formed by the conduction $5d$ bands of interfacial Ta and, predominantly, by the $3d$ bands of Ti in the first and second u.c., with major contributions from their in-plane oriented $d$-orbitals.
\begin{figure*}[!t]
    \centering
    \includegraphics[width=0.95\textwidth, height=0.40\textheight, keepaspectratio]{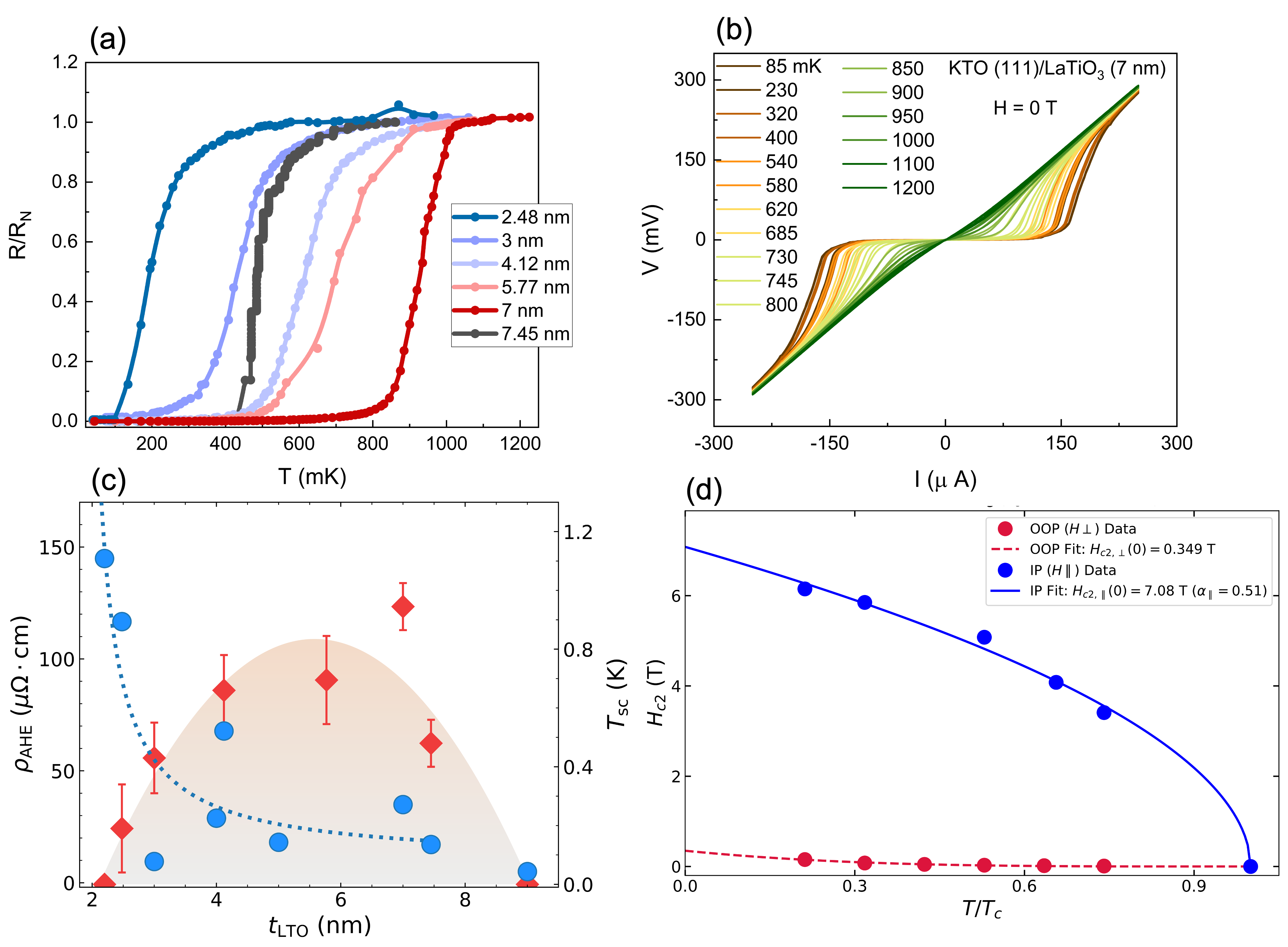}
    \caption{Superconductivity at $\mathrm{KTO}(111)/\mathrm{LTO}$ interfaces. (a)~Temperature dependence of normalized electrical resistance $R/R_{\mathrm{N}}$ ($R_{\mathrm{N}}$: normal-state resistance) for several $\mathrm{KTO}/\mathrm{LTO}$ heterostructures with different $t_{\text{LTO}}$ values shown in the figure. (b)~Voltage--current characteristics of a $\mathrm{KTO}/\mathrm{LTO}$ heterostructure with $t_{\text{LTO}} \sim 7\text{ nm}$. (c)~Variation of $\rho_{\text{AHE}}$ (at $2\text{ K}$) and $T_{\text{SC}}$, determined from resistance versus $T$ curves measured in zero magnetic field and with $I = 25\ \mu\text{A}$, as a function of $t_{\text{LTO}}$. The latter exhibits a dome shape. (d)~In-plane and out-of-plane extrapolated upper critical field as a function of reduced temperature $t = \frac{T}{T_{\text{SC}}}$ for the $\mathrm{KTO}(111)/\mathrm{LTO}\ (7\text{ nm})$ sample.}
    \label{fig:fig4}
\end{figure*}
In addition to magnetism, we find clear evidence of superconductivity at (111) KTO/LTO interfaces. Figure 4a shows the temperature dependence of the normalized electrical resistance ($R/R_{\mathrm{N}}$, where $R_{\mathrm{N}}$ is the normal-state resistance) for several KTO/LTO heterostructures with varying LTO thickness. The superconducting characteristic current--voltage ($I\text{--}V$) measurements performed on a representative $7\text{ nm}$-thick sample at various temperatures up to the superconducting $T_{\mathrm{SC}}$ are shown in Fig.~4b. A critical supercurrent of up to $\sim 150\,\mu\mathrm{A}$ is measured for this $7\text{ nm}$ KTO (111)/LTO sample at base temperature and in the absence of any magnetic field. For this sample, our estimation of the superconducting Bardeen--Cooper--Schrieffer (BCS) gap $\Delta = 1.764\,k_{\mathrm{B}}T_{\mathrm{SC}} \approx 0.144\text{ meV}$. We find that the superconducting transition temperature $T_{\mathrm{SC}}$ depends strongly on LTO thickness. For thin LTO layers, $T_{\mathrm{SC}}$ is strongly suppressed, as shown in Fig.~4a. As the LTO thickness $t_{LTO}$ increases, $T_{\mathrm{SC}}$ rises, reaching a maximum of $\approx$ $\sim 1\text{ K}$ at $t_{\mathrm{LTO}} \approx 7\text{ nm}$, before decreasing sharply for thicker layers. We conjecture that the tilting of the $\mathrm{TiO}_6$ octahedra evolves with the experimentally investigated LTO film thickness, thereby influencing the magnetic configuration at the KTO/LTO interface (see interfacial magnetic moments at the interface reported in Table~S1). For thin LTO films, the interfacial state exhibits a finite ferromagnetic polarization, which suppresses the emergence of superconductivity. As the LTO thickness increases, magnetic configurations that are metastable in thin films may become energetically stabilized. In particular, the interlayer AFM configuration leads to a magnetically compensated interface, potentially providing an explanation for the superconducting behavior experimentally observed in KTO/LTO heterostructures with LTO thicknesses ranging from $3$ to $8\text{ nm}$. In contrast, sufficiently thick LTO films are expected to recover the bulk G-type AFM order, while retaining a finite ferromagnetic moment in the interfacial Ti layer. Such an interfacial magnetization could once again inhibit Cooper pairing and, consequently, suppress superconductivity.

From the above experimental results, we construct a LTO thickness-dependent phase diagram of the magnetic and superconducting phases (see Fig.~4c). This phase diagram reveals a clear competition between ferromagnetic and superconducting order parameters. For very thin LTO layers ($t_{LTO}$ $\le 2.2\text{ nm}$), where we find evidence for ferromagnetism, no superconducting transition is observed down to $50\text{ mK}$ or even down to the base temperature. For instance, the I-V curves for KTO/LTO samples with $t_{LTO}$ $\approx 2.2\text{ nm}$ demonstrate a complete absence of superconductivity down to a base temperature of $20\text{ mK}$ (see Fig.~S8). As the LTO thickness increases, the ferromagnetic response is strongly suppressed and superconductivity emerges, with $T_{\mathrm{SC}}$ initially increasing and reaching a maximum at $t_{LTO}$ $\approx 7\text{ nm}$. The superconducting phase thus forms a dome-like structure as a function of LTO thickness. Such a superconducting dome coexisting with a competing magnetic phase is a hallmark of unconventional superconductors, including cuprates, pnictides, and nickelates. Remarkably, our results show that interfacial superconductivity in KTO-based LTO heterostructures exhibits a similarly rich phase diagram. To our knowledge, this type of thickness-tuned superconducting dome has not previously been observed in KTO-based interfaces, however a similar behavior of the $T_{\mathrm{SC}}$ as function of $n_{s}$ was reported for KTO (111)/LaMnO\textsubscript{3} interfaces\cite{RN41}, noting that LaMnO\textsubscript{3} is also a bulk antiferromagnet with $T_{\mathrm{N}} \approx 140\text{ K}$\cite{RN42}.

Anisotropic superconductivity ($\gamma$) in other KTO (111)- heterostructures has previously been reported at KTO/LaSrMnO\textsubscript{3} ($\gamma = \frac{H_{c2,\parallel}(0)}{H_{c2,\perp}(0)} \approx 20$ ) and KTO/EuO ($\gamma$ $\approx 10$) interfaces\cite{RN26,RN43}. To explore a comparable behavior in KTO (111)/LTO heterointerfaces we cooled a representative KTO(111)/LTO ($7\text{ nm}$) sample to temperatures lower than $T_{\mathrm{SC}}$ and measured the magnetic-field-dependent electrical resistance in both in-plane and out-of-plane configurations across temperatures ranging from base temperature to above the superconducting transition (Fig.~4d). From these measurements, we extracted the upper critical field $H_{c2}$ at $0.9\,R_{\mathrm{N}}$ ($R_{\mathrm{N}}$: normal state resistance) for each corresponding $T_{\mathrm{SC}}$.

The interpolated in-plane and out-of-plane upper critical fields are displayed in Fig.~4d. The temperature dependence of the in-plane and out-of-plane upper critical fields, $H_{\mathrm{c2},\parallel}(T)$ and $H_{\mathrm{c2},\perp}(T)$, was fitted using the empirical modified Ginzburg--Landau phenomenology:$H_{\mathrm{c2}}(T) = H_{\mathrm{c2}}(0)\left[1 - (T/T_{\mathrm{c}})\right]^{\alpha}$, $\alpha$ is the dimensionality constant. The superconducting state in the KTO(111)/ LTO heterostructure exhibits pronounced anisotropy, characterized by an extrapolated $H_{\mathrm{c2},\parallel}(0) = 7.08\text{ T}$ and $H_{\mathrm{c2},\perp}(0) \approx 0.35\text{ T}$, yielding a remarkably high anisotropy ratio of $\gamma \approx 20.29$ (Fig.~4d). These observations demonstrate that an anisotropic ferromagnetic state ($T \approx 2\text{ K}$, Fig.~S5c) precedes the emergence of a 2D superconducting state ($T_{\mathrm{SC}} < 1\text{ K}$), both of which exhibit pronounced anisotropy. Using the Ginzburg--Landau flux-quantization relations $H_{\mathrm{c2},\perp}(0)= \Phi_0 / (2\pi \xi_{\parallel}(0)^2)$, $H_{\mathrm{c2},\parallel}(0) = \Phi_0 / (2\pi \xi_{\parallel}(0)\xi_{\perp}(0))$, where $\Phi_0 = h/(2e) \approx 2.067 \times 10^{-15}\text{ Wb}$, the corresponding zero-temperature coherence lengths are derived as $\xi_{\parallel}(0) \approx 30.72\text{ nm}$ and $\xi_{\perp}(0) \approx 1.51\text{ nm}$. The out-of-plane coherence length ($\xi_{\perp} \approx 1.51\text{ nm}$) is substantially smaller than the physical film thickness ($t_{LTO} \approx 7\text{ nm}$), following the standard 2D Tinkham Ginzburg--Landau formalism, the effective thickness of the superconducting layer can be estimated via $d_{\mathrm{eff}} = \sqrt{12}\,\xi_{\parallel}\frac{H_{\mathrm{c2},\perp}}{H_{\mathrm{c2},\parallel}} \approx 5.26\text{ nm}$. This confirms that superconductivity does not utilize the full volume of the LTO layer. Instead, the superconducting condensate is strongly confined to an ultrathin sub-surface quantum channel at the heterointerface. This dimensional reduction is further corroborated by the in-plane critical field exponent ($\alpha_{\parallel} \approx 0.51$), which matches the theoretical strict 2D limit ($\alpha = 0.5$),definitively ruling out a bulk 3D anisotropic Ginzburg--Landau model. Furthermore, transport measurements for the same sample at $3\text{ K}$ reveal a sheet resistance $R_{\mathrm{s}} \approx 1323.5\,\Omega/\square$, sheet carrier density $n_{\mathrm{s}} \approx 1.15 \times 10^{14}\text{ cm}^{-2}$, and an electron mobility $\mu_{\mathrm{e}} \approx 40.1\text{ cm}^2/(\text{V}\cdot\text{s})$. Using the Drude relation for a 2DEG, $l \approx \frac{\hbar k_{\mathrm{F}}\mu_{\mathrm{e}}}{e}$ where the Fermi wavevector is defined as $k_{\mathrm{F}} \approx \sqrt{2\pi n_{\mathrm{s}}}$, we extracted an electronic mean free path of $l \approx 7.26\text{ nm}$.

The absence of superconductivity in the ultrathin regime at $t_{\mathrm{LTO}} \le 2.2\text{ nm}$ (see Fig.~S8) can be primarily attributed to a spatially congruent pair-breaking mechanism. Owing to the atomic-scale confinement of the interfacial 2DEG ($\xi_{\perp} \approx 1.51\text{ nm}$), the superconducting channel is entirely embedded within the peaked ferromagnetic signal at the interface (Fig.~4c). Within this boundary, a massive anomalous Hall response ($\rho_{\mathrm{AHE}} \approx 145\,\mu\Omega\cdot\text{cm}$) could signal an overpowering internal exchange field that can exert severe pair-breaking\cite{RN44}, likely precluding phase coherence and establishing a strongly competitive phase regime.

While variations in overlayer thickness (Fig.~4c) can in principle introduce extrinsic factors such as progressive strain relaxation or oxygen-vacancy fluctuations, our comprehensive characterization explicitly rules them out: potential structural disorder and defect scattering are excluded by the electron mobility ($\mu_{e}$), which remains consistently high across the thickness series, reaching $\sim 200\text{ cm}^2/(\text{V}\cdot\text{s})$ at $20\text{ K}$. Because the growth conditions were kept the same for all samples, and every sample in the thickness series undergoes the exact same post-growth cooling protocol coupled with the sharp, non-monotonic behaviors of both sheet carrier density ($n_{s}$), and sheet resistance ($R_{s}$) as shown in Fig.~1d and Fig.~S10, respectively[19], consequently, monotonic defect accumulation and oxygen vacancies are unlikely[45][19][45]. Furthermore, any notion of defect-driven or smeared-out suppression of superconductivity is decisively excluded by our critical field data demonstrating robust two-dimensional confinement (see Fig. 4d), featuring a massive in-plane upper critical field $H_{\mathrm{c2},\parallel}(0) = 7.08\text{ T}$ versus $H_{\mathrm{c2},\perp}(0) = 0.349\text{ T}$ and anisotropic coherence lengths of $\xi_{\parallel} \approx 30.72\text{ nm}$ and $\xi_{\perp} \approx 1.51\text{ nm}$. The ultra-short $\xi_{\perp} \approx 1.51\text{ nm}$ confirms that the superconducting state is strictly confined to a few unit cells directly at the interface, making it exquisitely responsive to local quantum confinement and subband redistribution rather than random bulk artifacts. Taken together with the systematic evolution of the out-of-plane anomalous Hall effect ($\rho_{\mathrm{AHE}}$).

A central question regarding the interfacial KTO(111)/LTO 2DEG is whether ferromagnetism and superconductivity coexist uniformly as reported by Zhang et al.,[29] or compete mutually at the interface. Our experiments demonstrate that robust ferromagnetism and superconductivity are mutually exclusive across the thickness series: specifically, the ferromagnetic sample exhibiting the strongest anomalous Hall effect signature ($t_{LTO} \approx 2.2\text{ nm}$) remains non-superconducting down to $\approx 20\text{ mK}$ (see Fig.~S8). Because true coexistence requires the simultaneous observation of both orders within the same domain, this evidence rules out the first scenario for coexistence. To further probe the interplay between these two phases, we examine the low-field anisotropic magnetotransport response of the KTO/LTO with $t_{LTO} \approx 7.0\text{ nm}$ at T $\approx 0.50\text{ K}$, well below $T_{\mathrm{SC}}$ of this sample (see Fig.~S9). While the robust butterfly-shaped anisotropic magnetoresistance (AMR) hysteretic loops– a hallmark of ferromagnetic domain-wall scattering[4]– are observed for this sample in the normal state above the $T_{\mathrm{SC}}$ (at $1.7\text{--}2.3\text{ K}$), these butterfly magnetoresistance signatures are completely absent below $T_{\mathrm{SC}}$ and transitions into a V-shaped non- hysteretic magnetoresistance profile for same sample (see Fig.~S9). This indicates that the onset of macroscopic superconductivity suppresses or masks the normal-state domain-wall scattering contributions. Together, these findings strongly support the scenario of a direct competition between superconductivity and ferromagnetism in 2DEG at the KTO/LTO heterointerface.

The in-plane critical field $H_{\mathrm{c2},\parallel}(0) = 7.08\text{ T}$ exceeds the standard Clogston- Chandrasekhar paramagnetic (Pauli) limit\cite{RN45} ($B_{\mathrm{P}} = 1.86\,T_{\mathrm{SC}} \approx 1.76\text{ T}$ for $T_{\mathrm{SC}} \approx 0.945\text{ K}$), resulting in a large Pauli violation ratio of $\approx 4.023$. In ferromagnetic system, such enhancement is frequently evaluated as spin-triplet pairing\cite{RN46}. However, because our system operates in the dirty limit ($l \approx 7.26\text{ nm} \ll \xi_{\parallel} \approx 30.72\text{ nm}$), p-wave triplet states will lack the protection of Anderson’s theorem and would be highly vulnerable to non-magnetic disorder scattering\cite{RN47}. Combined with the experimental observation that ferromagnetism disappearance below the $T_{\mathrm{SC}}$, pure spin-triplet pairing is unlikely to serve as the primary channel. Similarly, for the Fulde–Ferrell–Larkin–Ovchinnikov (FFLO), which requires clean limit. The$H_{\mathrm{c2},\parallel}(0)$ exceeds the weak-coupling limit by a factor of $4$ ($H_{\mathrm{c2},\parallel}/H_{\mathrm{P}}$), while a modified $g$-factor ($H_{\mathrm{P}} = \Delta/(g\mu_{\mathrm{B}})$) could contribute to Zeeman resilience. Explaining a large enhanced $H_{\mathrm{c2},\parallel}(0) = 7.08\text{ T}$ requires an implausibly small effective $g^{*} = 0.5$, a drastic deviation from $g = 2$, pointing toward additional cooperative mechanisms. Thereby, a modified g-factor mechanism is unlikely. Instead, because the KTO(111)/LTO heterostructure forms an asymmetric interface between distinct oxides along the (111) direction, structural inversion symmetry is inherently broken at the interface. Together with the large atomic spin–orbit coupling of Ta 5d states at KTO side\cite{RN30}, this broken inversion symmetry provides the structural prerequisite for interfacial Rashba-type spin–orbit effects, as previously established in KTO (111) 2DEGs\cite{RN48,RN49}. This may contribute to suppressing Zeeman pair-breaking and helping the superconducting condensate persist in high parallel fields. Consequently, it can result in a high-field spin resilience alongside dirty-limit spin–orbit scattering in presence of the 2D confinement in KTO(111)/LTO 2DEGs.

\section{Conclusion}
In summary, we have grown high quality thin films of the antiferromagnetic Mott insulator LaTiO\textsubscript{3} on KTaO\textsubscript{3} (111) substrates using molecular beam epitaxy. We find that the 2DEG that is formed at the interface exhibits both superconductivity and magnetism, which compete with one another. The upper critical field is strongly anisotropic, with a large in-plane $H_{\mathrm{c2}}$ that exceeds the Pauli limit. Our magneto-transport measurements establish an intrinsic, interfacial induced ferromagnetic order in the 2DEG while preserving high electron mobility. First-principles calculations identify the underlying mechanism as a modification of the TiO6 octahedral tilting at the interface. The interplay between superconductivity and ferromagnetism , together with anisotropy, broken inversion symmetry, and strong spin-orbit coupling is fascinating and a central theme in unconventional superconductors. Its emergence in two dimensions at the KTO/LTO interface, as observed in this work, provides a new platform to explore this interplay.

\section{Methods}

\textbf{Sample Growth}\\
Heterostructures of (111) KTO/LTO were grown by oxide molecular beam epitaxy (MBE) using a VEECO GEN-10 advanced deposition system. KTO substrates ($5\text{ mm} \times 5\text{ mm}$, from MTI Corporation) were chemically pre-cleaned using a sequential ultrasonic bath of acetone, methanol, and isopropanol for 5 min each, followed by drying with nitrogen. The substrates were outgassed in the load lock chamber at approximately $4 \times 10^{-8}\text{ Torr}$ pressure at $200\,^{\circ}\text{C}$ prior to insertion into the main growth chamber. In the growth chamber (base pressure $< 1.5 \times 10^{-10}\text{ Torr}$), substrates were heated to $820\,^{\circ}\text{C}$ in the presence of ozone for $10\text{ min}$. The LTO layers were grown at a substrate temperature of $800\,^{\circ}\text{C}$ under an ozone pressure of $8 \times 10^{-8}\text{ Torr}$. La and Ti fluxes were generated using Knudsen cells held at $1305\,^{\circ}\text{C}$ and $1260\,^{\circ}\text{C}$, respectively. Deposition rates were monitored using an in-situ quartz crystal monitor (QCM), with the LTO growth rate estimated at $t \sim 0.2\text{ nm/min}$. The QCM was utilized to calibrate the flux ratio to facilitate a stoichiometric $\mathrm{La:Ti}$ ratio that was confirmed by subsequent \emph{ex-situ} X-ray photoelectron spectroscopy analysis. Following deposition, samples were cooled \emph{in-situ} to $700\,^{\circ}\text{C}$ under an ozone pressure of $8 \times 10^{-8}\text{ Torr}$ and subsequently cooled to room temperature in vacuum.\\
\textbf{Structural Characterization}\\
In-situ structure and surface characterizations were carried out using reflection high-energy electron diffraction (RHEED). Elemental composition was probed using ex-situ Rutherford Backscattering Spectroscopy (RBS) and X-ray photoelectron spectroscopy (XPS). Surface topography and roughness were characterized via atomic force microscopy (Bruker-Dimension). The crystal structure of the grown samples was investigated using a high-resolution X-ray diffractometer (HR-XRD, Bruker D8) equipped with a $\mathrm{Cu}\text{-}K\alpha$ source ($\lambda = 1.5418\text{ \AA}$) and a 4-circle goniometer; these measurements included $\theta\text{--}2\theta$ scans, X-ray reflectivity (XRR), and $\phi$-scans. The XRR scans were also used to provide further confirmation of the grown layers' thicknesses.\\
\textbf{Magnetic and electrical transport measurements}\\
Magnetic characterization was carried out using a Quantum Design SQUID magnetometer (MPMS3). SQUID magnetometry measurements were performed on as-grown samples ($5\text{ mm} \times 5\text{ mm}$) without any subsequent cutting, processing or surface treatment. Electrical transport measurements, including longitudinal resistance and Hall effect, were performed in a Quantum Design Dynacool Physical Property Measurement System (PPMS) using the van der Pauw geometry. A Keithley 6221 current source and a Keithley 2182A nanovoltmeter were used for electrical measurements. The electrical contacts were established by bonding Al wires to the four corners of the $5\text{ mm} \times 5\text{ mm}$ samples. Sheet carrier densities were extracted from the slope of the high-field Hall data and used in conjunction with sheet resistance to determine carrier mobility.
Ultra-low temperature transport measurements were conducted in a Bluefors dilution refrigerator equipped with high-frequency electronic filters. Direct current-voltage (IV) characteristics were measured using a Keithley 6221 current source and a Keithley 2182A nanovoltmeter. Samples measured in the dilution refrigerator were also prepared with Al-wire bonding in the van der Pauw geometry.\\
\textbf{X-ray magnetic circular dichroism (XMCD)}\\
XMCD measurements were carried out at the BOREAS beamline (BL 29) at the ALBA synchrotron in Barcelona, Spain. All samples were measured in the total electron yield (TEY) mode under grazing incidence geometry of the x-ray beam (the angle between the x-ray beam and the sample’s surface is set at 20 deg) at the Ti-L2,3 edge with opposite beam helicities (left and right circular polarized) at a temperature of 2 K. The spectra were collected under an in-plane applied magnetic field of + 6 T and – 6 T. Each TEY spectra were recorded several times in order to achieve good statistics. The value of the TEY just prior to the absorption edge is subtracted and the edge jump normalized to 1 after the edge. Finally, the XMCD is obtained from the difference between the normalized TEY intensity for left and right-circularly polarized x-rays.\\
\textbf{First-Principles calculations}\\
We simulate from first principles (111) KTO/LTO heterostructures focusing on the magnetism of the LTO overlayers. The electronic properties and structural optimization of KTO/LTO were computed using the VASP code\cite{RN50} within the Perdew-Burke-Ernzerhof generalized-gradient approximation\cite{RN51} (GGA-PBE) of the exchange-correlation potential. The electron-ion interactions were described by projector-augmented wave pseudo-potentials. The electronic wave functions were represented by plane waves with a cutoff energy of $450\text{ eV}$. Ionic relaxations were performed using the conjugate-gradient algorithm until the Hellmann-Feynman forces became less than $1.2 \times 10^{-2}\text{ eV/\AA}$. After relaxation of each KTO/LTO supercell the spin-polarized density of states (DOS) was computed using the tetrahedron method on the $\Gamma$-centered and dense $k$-mesh. Additionally, the DOS and band structure calculations, $E(k)$, were performed in the presence of SOC using the noncollinear VASP option\cite{RN52}. This allows us to treat the 2DEG system with both Rashba and non-Rashba spin splitting. For the Mott insulator LTO, the U parametrization\cite{RN53} of $U_{\mathrm{eff}} = 2.3\text{ eV}$ was applied to the 3d orbitals of Ti that gives for orthorhombic (Pnma) lanthanum titanate (i) a band gap of $0.5\text{ eV}$, (ii) a G-type antiferromagnetic structure and (iii) a Ti magnetic moment of $0.7\,\mu_{\mathrm{B}}$.
The LTO/KTO (111) interface was simulated using a $140$-atom $8\text{-f.u.}$-thick/$4\text{-f.u.}$-thick supercell, where each atomic layer contains two f.u. of $ABO_{3}$. Except for the two bottom KTO layers which mimic the substrate, all other atoms of the supercell were allowed to relax. The experimental lattice parameters of orthorhombic LTO were used for the in-plane geometry. This set-up allows for all degrees of freedom, including $TiO_{6}$ tilting in LTO, G-type antiferromagnetism and an open surface\cite{RN37}.

\section{Acknowledgment}
We thank Manuel Vlavidares and Pierluigi Gargini, for their help in the XMCD experiments performed at the ALBA synchrotron. M.I.S.M thanks Inna Vishik for helpful discussions and guidance. M.I.S.M thanks Ke Zou and Annika Johansson for fruitful discussions. We thank Florian Thiele and Detlef Hartung for technical support. We thank Ajesh Gopi, Mirna Halawa, Swapna Mishra, Niels Schröter and Ruifeng Wang for useful discussions. Partial funding by the Egyptian ministry of scientific research and higher education is gratefully acknowledged. M.T acknowledges support from the Alexander Humboldt foundation.
\section{Author contributions}
M.I.S.M. and S.S.P.P. conceived the project. M.I.S.M. designed the experiments. M.I.S.M. grew the thin film samples by molecular beam epitaxy (Veeco GEN 10-MBE), and carried out the in-situ RHEED scans, performed the structural high -resolution x- ray diffraction measurements (XRD, XRR, $\phi$-scans), topography characterizations (atomic force microscopy) and x-ray photoelectron spectroscopy (XPS) measurements. M.I.S.M. performed the electrical and magnetic transport measurements using (PPMS, SQUID-VSM, MPMS3). M.T. and P.-J.Z. provided initial assistance with the calibration of the metal evaporation and ozone sources. M.I.S.M. performed all subsequent calibrations of the elemental fluxes from the effusion cells using a quartz crystal microbalance (QCM) and grew all samples. I.K. carried out RBS analysis. I.M., S.O., A.E. and S.L. performed the DFT calculations based on a discussion with M.I.S.M., B.P. and S.S.P.P. B.P. and M.I.S.M. performed the ultra-low temperature (mK) transport measurements using BlueFors system and they analyzed the result of Bluefors measurement. A.K.S. performed the XMCD measurement at ALBA synchrotron, did the initial analysis of it and helped M.I.S.M. in the XMCD data interpretation. B.P., A.K.S., P-J. Z., M.T. and S.S.P.P. revised the manuscript which was written by M.I.S.M. M.I.S.M. analyzed, interpreted all the results. S.S.P.P. supervised the project. M.I.S.M. wrote the manuscript, which was revised by S.S.P.P. and B.P.

\bibliographystyle{unsrtnat}
\bibliography{references}

\clearpage
\twocolumn[{%
  \begingroup
  \begin{center}
    {\Large \textbf{Supplementary Information for:}}\\[0.6em]
    {\Large \textbf{Competition between superconductivity and ferromagnetism in two-dimensional electron gases at (111) KTaO\textsubscript{3}/LaTiO\textsubscript{3} interfaces}}\\[1.0em]
    {\normalsize
    Mostafa I. S. Marzouk\textsuperscript{1,2,*},
    Anupam K. Singh\textsuperscript{1}, Igor Maznichenko\textsuperscript{1,3},
    Malleswararao Tangi\textsuperscript{1,4},\\
    Sergey Ostanin\textsuperscript{3}, Ilya Kostanovski\textsuperscript{1}, Pierre-Jean Zermatten\textsuperscript{1}, Arthur Ernst\textsuperscript{1,5},\\
    Samir Lounis\textsuperscript{3,6}, Banabir Pal\textsuperscript{1}, and Stuart S. P. Parkin\textsuperscript{1}}\\[0.8em]
    {\small
    \textsuperscript{1}Max-Planck Institute of Microstructure Physics, Weinberg 2, 06120 Halle, Germany.\\
    \textsuperscript{2}Department of Physics, Faculty of Science, Capital University, 11795 Cairo, Egypt.\\
    \textsuperscript{3}Institute of Physics, Martin Luther University Halle-Wittenberg, 06120 Halle, Germany.\\
    \textsuperscript{4}Indian Institute of Technology Guwahati, 781039 Guwahati, India.\\
    \textsuperscript{5}Institute for Theoretical Physics, Johannes Kepler University, Altenberger Stra\ss e 69, 4040 Linz, Austria.\\
    \textsuperscript{6}Halle-Berlin-Regensburg Cluster of Excellence ``Center for Chiral Electronics'', Germany.}
  \end{center}
  \endgroup
  \vspace{1.0em}
}]

\setcounter{figure}{0}
\setcounter{table}{0}
\setcounter{equation}{0}
\renewcommand{\thefigure}{S\arabic{figure}}
\renewcommand{\thetable}{S\arabic{table}}
\renewcommand{\theequation}{S\arabic{equation}}

\setlength{\parskip}{0.35em}
\captionsetup{font=small,labelfont=bf,skip=4pt}

\makeatletter
\@ifundefined{theHfigure}{}{%
  \renewcommand{\theHfigure}{S\arabic{figure}}%
  \renewcommand{\theHtable}{S\arabic{table}}%
  \renewcommand{\theHequation}{S\arabic{equation}}%
}
\makeatother

\newcommand{\sifig}[4]{%
  \par\addvspace{0.5em}%
  \noindent\begin{minipage}[t]{\columnwidth}
    \centering
    {\normalsize\bfseries #1\par\nobreak\vspace{0.25em}}%
    \includegraphics[width=\columnwidth,height=0.35\textheight,keepaspectratio]{#2}\par\nobreak\vspace{0.2em}%
    \captionof{figure}{#3}%
    \label{#4}%
  \end{minipage}%
  \par\addvspace{0.5em}%
}

\noindent During molecular beam epitaxy (MBE) growth of the $\mathrm{KTO}/\mathrm{LTO}$ heterostructure, \emph{in situ} real-time reflection high-energy electron diffraction (RHEED) oscillations were recorded. As shown in Fig.~\ref{fig:s1}(a), these oscillations confirm a layer-by-layer growth mode. Surface topography and root-mean-square (RMS) roughness were measured using atomic force microscopy (AFM) at $5~\mu\mathrm{m} \times 5~\mu\mathrm{m}$ and $2~\mu\mathrm{m} \times 2~\mu\mathrm{m}$ scanning scales, respectively (Figs.~\ref{fig:s1}(b) and \ref{fig:s1}(c)). The sheet resistance of the $\mathrm{KTO}(111)/\mathrm{LTO}$ heterostructures at various $\mathrm{LTO}$ thicknesses ($t_{\mathrm{LTO}}$) was measured from $300\text{ K}$ down to $1.8\text{ K}$, demonstrating clear metallic behavior (Fig.~\ref{fig:s1}(d)). The inset of Fig.~\ref{fig:s1}(d) plots the sheet resistance as a function of $\mathrm{LTO}$ thickness at selected temperatures, revealing a non-monotonic trend characteristic of 2D conduction.

\sifig{Structural and Electrical Characterization}{"Fig._S1.png"}{%
  \textbf{(a)} \textit{In situ} RHEED oscillations recorded during the growth of LTO on a KTO (111) single-crystal substrate, indicating a layer-by-layer growth mode. \textbf{(b, c)} Atomic force microscopy (AFM) topography images of a KTO (111)/LTO (4~nm) sample at $5~\mu\mathrm{m} \times 5~\mu\mathrm{m}$ and $2~\mu\mathrm{m} \times 2~\mu\mathrm{m}$ scanning scales, respectively. \textbf{(d)} Temperature dependence of the sheet resistance for KTO (111)/LTO heterostructures across various representative LTO layer thicknesses. The inset displays the sheet resistance as a function of LTO thickness at selected temperatures (3~K, 20~K, 50~K, 150~K, and 300~K) for the (111)-oriented interfaces.
}{fig:s1}
\sifig{Anti-symmetrizing the transverse Hall resistance $\mathbf{R}_{\mathbf{xy}}$ data}{"Fig._S2.png"}{%
  The procedures that were used for anti-symmetrizing the transverse Hall resistance $R_{xy}$ data~\sref{1}. \textbf{(a)} As-measured $R_{xy}(H)$ data. \textbf{(b)} Anti-symmetrized $R_{xy}$ component as obtained from $R = \frac{R_{xy}(H_{(+)}) - R_{xy}(H_{(-)})}{2}$. \textbf{(c)} Linear interpolation of the high-field data is used for the slope correction. \textbf{(d)} The offset is removed by subtracting $R - \frac{R_{\max} + R_{\min}}{2}$. \textbf{(e)} Final result of the anomalous Hall effect hysteresis loop. \textbf{(f)} Same data as in \textbf{(e)} showing the data points.
}{fig:s2}

\sifig{Thickness dependent Anomalous Hall data at 2K:}{"Fig._S3.png"}{%
  Anomalous Hall effect: $\rho_{xy}$ vs.\ $H$ of $\mathrm{KTO}(111)/\mathrm{LaTiO}_3$. The anomalous Hall resistivity is shown as a function of $\mathrm{LTO}$ thickness measured at $2\text{ K}$.
}{fig:s3}

\sifig{Temperature-dependent out-of-plane magnetization:}{"Fig._S4.png"}{%
  Magnetization: out-of-plane $M(H)$ hysteresis loops of $\mathrm{KTO}(111)/\mathrm{LaTiO}_3$ ($2.5\text{ nm}$) sample measured with an out-of-plane (OOP) magnetic field as a function of temperature from $2\text{ K}$ to $80\text{ K}$. At low temperatures, a small square kink near zero fields is observed in the hysteresis loops. Note that here in this figure the diamagnetic contribution was subtracted at the high field according to the slope of the data at $80\text{ K}$ for all loops.
}{fig:s4}

\noindent In order to investigate the origin of the magnetism emerging at the KTO/LTO interfaces, we have carried out x-ray magnetic circular dichroism (XMCD) measurements~\sref{2}. XMCD measurements were performed at the $\mathrm{Ti}\text{-}L_{2,3}$ edges since Ti has been reported to be the origin of ferromagnetic ordering in other oxide 2DEGs~\sref{3--5}. X-ray absorption data were collected for both left- and right-handed circular polarization of the incident x-ray beam in the in-plane magnetic fields of $+6\text{ T}$ and $-6\text{ T}$ for two samples with the same LTO thickness ($2.5\text{ nm}$) grown on $\mathrm{KTO}(111)$ (see Fig.~\ref{fig:s5}(a)). The peak position and shape of the $\mathrm{Ti}\text{ }L_3$ and $L_2$ edges are in good agreement with those data reported for $\mathrm{STO}/\mathrm{LaTiO}_3$~\sref{6}. The resulting XMCD signals obtained at $+6\text{ T}$ and $-6\text{ T}$ are nearly mirror images of one another (Fig.~\ref{fig:s5}(b)), consistent with a field induced ferromagnetic ordering signal (moment $= 0.011\text{ }\mu_{\mathrm{B}}/\mathrm{Ti}^{3+}$). However, it is well known that it is very difficult to extract a reliable value of the Ti magnetic moment from these data due to the small spin-orbit splitting~\sref{3,7}.

\sifig{X-ray magnetic circular dichroism (XMCD):}{"Fig._S5.png"}{%
  (a) X-ray absorption spectra (XAS) measured at $\mathrm{Ti}\text{-}L_{2,3}$ edge at temperature $2\text{ K}$, for $(111)$-oriented $\mathrm{KTO}/\mathrm{LTO}$ ($2.5\text{ nm}$) interface, (b) $\mathrm{Ti}\text{-}L_{2,3}$ XMCD signal of $\mathrm{KTaO}_3(111)/\mathrm{LaTiO}_3$ ($2.5\text{ nm}$) heterostructure performed at the $\mathrm{Ti}$-edge. (c) Magnetic moment $M$ as a function of external magnetic field, a measurement performed using VSM-SQUID at $2\text{ K}$ for the same sample ($2.5\text{ nm}$), comparing in-plane (blue circles) and out-of-plane (red circles) field orientations.
}{fig:s5}

\noindent Oxygen vacancies were created in the $\mathrm{KTO}$ substrate at various concentrations; the calculated corresponding magnetic moment values per formula unit and per oxygen vacancy are represented on the $y$-axis of Fig.~\ref{fig:s6}(b).

\sifig{Density functional theory of oxygen vacancy induced magnetism:}{"Fig._S6.png"}{%
  (a) The bottom of conduction band shifts relative to the Fermi level of $\mathrm{KTaO}_3$ as a function of oxygen vacancies at different concentrations. (b) The calculated magnetic moment value per oxygen vacancy (in red) and per formula unit (in black) as a function of the oxygen vacancies.
}{fig:s6}

\sifig{Cation and layer-resolved DOS}{"Fig._S7.png"}{%
  The cation and layer-resolved DOS calculated for the energetically preferable magnetic configuration of the $8$-u.c.-thick $\mathrm{LTO}$ overlayer relaxed on $\mathrm{KTO}(111)$ with ferromagnetic alignment of the first three $\mathrm{Ti}$ layers, as shown in main text Figure~3(b). The 2DEG at the interface is formed primarily by $\mathrm{Ti}$ $d$-orbitals in the growth plane: $d_{xy}$ and $d_{x^2-y^2}$. In our calculation, the $\mathrm{Ti}(\mathrm{I})$ and $\mathrm{Ti}(\mathrm{I}+1)$ layers provide the dominant contribution to the 2DEG. The $\mathrm{KTO}$ layer near the interface contributes to conductivity via $\mathrm{Ta}(\mathrm{I})$ $d$-orbitals, while deeper layers exhibit the insulating character of $\mathrm{KTO}$; see LDOS for $\mathrm{Ta}(\mathrm{I}-1)$.
}{fig:s7}

\sifig{Absence of Superconductivity}{"Fig._S8.png"}{%
  Voltage--current characteristics ($V\text{--}I$) curve of the ferromagnetic $\mathrm{KTO}(111)/\mathrm{LTO}$ for $t_{\mathrm{LTO}} = \text{(a) } 2.2\text{ nm}$ and $\text{(b) } 9.0\text{ nm}$ samples where no signatures of superconductivity were observed down to a base temperature of $\approx 20\text{ mK}$.
}{fig:s8}

\sifig{Absence of ferromagnetism below the $T_{\mathrm{SC}}$:}{"Fig._S9.png"}{%
  Magnetoresistance as a function of the magnetic field sweeping measured at various temperatures: (a) above $T_{\mathrm{SC}}$ (measured at $1.70$, $2.0$, and $2.30\text{ K}$), showing a butterfly magnetoresistance hysteresis, and (b) normalized magnetoresistance below $T_{\mathrm{SC}}$ (measured at $0.5\text{ K}$), showing the absence of butterfly-shaped magnetoresistance. The hysteretic butterfly anisotropic magnetoresistance loop nearly vanished at this temperature below $T_{\mathrm{SC}}$.
}{fig:s9}

\sifig{Non-monotonic behavior of the sheet resistance as a function of $t_{\mathrm{LTO}}$:}{"Fig._S10.png"}{%
  Sheet resistance $R_s$ as a function of $t_{\mathrm{LTO}}$ of $\mathrm{KTO}(111)/\mathrm{LTO}$ measured at various temperatures ($3\text{ K}$, $20\text{ K}$, $50\text{ K}$, $150\text{ K}$, and $300\text{ K}$), showing a non-monotonic behavior typical of 2DEGs.
}{fig:s10}

\clearpage
\noindent\begin{minipage}{\textwidth}
  \captionsetup{type=table,font=small,labelfont=bf,skip=3pt}

  \caption{The relative energy hierarchy of the four magnetic configurations within their three interfacial LTO(111) layers, which are shown in Figure~3 and which were calculated from first principles for the 8-u.c.-thick LTO overlayer relaxed on KTO(111). The Ti local magnetic moment directions for each configuration are shown also in the main text Figure~3(b--e). The most energetically preferable configuration corresponds to the ferromagnetic (FM) alignments within the first three Ti layers, as shown in Fig.~3(b). The G-type AFM configuration corresponds to bulk LTO, while the intralayer AFM (A-AFM) configuration suppresses the induced magnetic moment on interfacial Ta to its almost zero value.}
  \vspace{1.2em}
  \label{tab:s2}
  \begingroup
  \centering
  \small
  \setlength{\tabcolsep}{7pt}
  \renewcommand{\arraystretch}{1.0}
  \begin{tabular}{@{} l c c c c @{}}
    \toprule
    & \textbf{FM} & \textbf{NC} & \textbf{A-AFM} & \textbf{G-AFM} \\
    \midrule
    \textbf{$\Delta E$ per f.u. (meV)} & 0 & 7 & 18 & 25 \\
    \multicolumn{5}{@{}l}{\textbf{Magnetic moments ($\mu_{\mathrm{B}}$)}} \\
    \textbf{Ta (I)} & 0.08 & 0.07 & $\pm 0.01$ & 0.06 \\
    \textbf{Ti (I)} & 0.69 & 0.66 & $\pm 0.62$ & 0.59 \\
    \textbf{Ti (I+1)} & 0.71 & 0.69 & $\pm 0.68$ & $-0.61$ \\
    \textbf{Ti (I+2)} & 0.70 & 0.69 & 0.68 & 0.63 \\
    \bottomrule
  \end{tabular}
  \endgroup
\end{minipage}
\needspace{12\baselineskip}
\section*{Supplementary References}
\begingroup
\small
\setlength{\parindent}{0pt}
\setlength{\parskip}{3pt}

[1] Al-Tawhid, A. H., Kanter, J., Hatefipour, M., Irving, D. L., Kumah, D. P., Shabani, J., \& Ahadi, K. \textit{J. Electron. Mater.} \textbf{51}, 7073 (2022).

[2] van der Laan, G., \& Figueroa, A. I. \textit{Coord. Chem. Rev.} \textbf{277}, 95 (2014).

[3] Br{\'e}hin, J., Chen, Y., D'Antuono, M., Varotto, S., Stornaiuolo, D., Piamonteze, C., Varignon, J., Salluzzo, M., \& Bibes, M. \textit{Nat. Phys.} \textbf{19}, 823 (2023).

[4] Lee, J. S., Xie, Y. W., Sato, H. K., Bell, C., Hikita, Y., Hwang, H. Y., \& Kao, C. C. \textit{Nat. Mater.} \textbf{12}, 703 (2013).

[5] Stornaiuolo, D., Cantoni, C., De Luca, G. M., Di Capua, R., Di Gennaro, E., Ghiringhelli, G., Jouault, B., Marr{\`e}, D., Massarotti, D., Granozio, F. M., Pallecchi, I., Piamonteze, C., Rusponi, S., Tafuri, F., \& Salluzzo, M. \textit{Nat. Mater.} \textbf{15}, 278 (2016).

[6] Leng, H., Xu, K., Tian, H., He, Y., Zhao, Y., Xu, M., Yu, X., Breese, M. B. H., Zhang, H., Liu, Z., Shen, D., Wu, X., Yi, J., \& Qiao, L. \textit{Appl. Phys. Lett.} \textbf{124}, 181604 (2024).

[7] Shibata, G., Won, C., Kim, J., Nonaka, Y., Ikeda, K., Wan, Y., Suzuki, M., Koide, T., Tanaka, A., Cheong, S.-W., \& Fujimori, A. \textit{J. Phys. Chem. C} \textbf{125}, 12929 (2021).
\endgroup
\end{document}